# Comment on “Parton-Hadron-Quantum-Molecular Dynamics (PHQMD) - A Novel Microscopic N-Body Transport Approach for Heavy-Ion Collisions, Dynamical Cluster Formation and Hypernuclei Production”

V. A. Kizka[1,2]

[1] *Institute for Safety Problems of Nuclear Power Plants, Chornobyl, Ukraine*
[2] *V. N. Karazin Kharkiv National University, Kharkiv, Ukraine*

**Abstract:** J. Aichelin et al. (arXiv:1907.03860) presented a comparison of the PHQMD calculations (with soft- and hard-EoS versions) with experimental data on hadronic observables, including rapidity distributions and $m_T$- or $p_T$-spectra of $p^{+/-}$, (anti-)Lambda, $\pi^{+/-}$, $K^{+/-}$ in central heavy-ion collisions over the energy range from SIS to RHIC. They also compared the production of light clusters ($p$, $d$, $t$, $^3He$, and $^4He$) with experimental data at $\sqrt{s_{NN}}$ = 4.8 GeV and reported “good agreement” between theory and experiment. We performed a $\chi^2$ goodness-of-fit test to quantify this statement. Both versions of PHQMD exhibit statistically significant discrepancies with experimental data, with p-values below 0.001 for the complete set of considered data at all collision energies except $\sqrt{s_{NN}}$ = 11.5 GeV, where the hard-EoS version yields $p$ = 1.00 (rounded to two decimal places), indicating no statistically significant discrepancy between calculations and experiment according to the applied test. Despite the statistically significant discrepancies between PHQMD calculations and experimental data at the other collision energies, we consider PHQMD (for both EoS) to be a good phenomenological model because its predictions reproduce the experimental observables to within approximately one order-of-magnitude level and capture the trends in the evolution of particle distributions with the relevant kinematic variables. From this perspective, any phenomenological model should be regarded as successful if it reproduces the characteristic scales of experimental observables and the main trends in their dependence on relevant physical variables, even if a statistically satisfactory quantitative agreement is not achieved. The p-value and any other quantitative criteria are useful for assessing improvements in new versions of a model and comparing it with competing theoretical approaches. Thus, we present the energy dependence of the $p$-value for central heavy-ion collisions in the SIS-AGS energy range, comparing the soft- and hard-EoS versions of PHQMD with each other and with the PHSD model, whose calculations and comparison with experimental data are also presented in the paper under consideration. The p-values for all three calculations increase by approximately 200 orders of magnitude between $\sqrt{s_{NN}}$ = 3.3 and 4.3 GeV, reaching a plateau at $\sqrt{s_{NN}}$ = 4.3 GeV. At $\sqrt{s_{NN}}$ = 3.8 GeV, the soft-EoS version exhibits a higher p-value than the other two calculations. At the energies below and above 3.8 GeV, however, the hard-EoS version yields higher p-values, indicating better relative agreement with the experimental data. These energy-dependent features were not identified in the original paper, where the comparison was limited to a qualitative analysis.

In Ref. [1], the PHQMD transport model was tested by comparing its calculations with experimental data on hadronic observables, specifically rapidity distributions and transverse-mass or transverse-momentum spectra of protons, antiprotons, pions, kaons, and (anti-)Λ hyperons produced in central heavy-ion collisions over the energy range from SIS to RHIC. Two versions of PHQMD were employed, featuring soft and hard equations of state (EoS) that differ in their parametrization of nuclear matter. In particular, the nuclear matter incompressibility parameter was set to $K$ = 200 MeV for the soft EoS and $K$ = 380 MeV for the hard EoS. Both versions were compared with experimental data from SIS up to the highest AGS energies. The PHSD model was also included in this comparison. The authors of Ref. [1] qualitatively analyzed the agreement of both PHQMD versions and PHSD with experimental data at SIS and AGS energies, as presented in more than 30 plots in Figs. 9–12 and 20 of Ref. [1]. We performed a quantitative statistical assessment of these data and extended the analysis to SPS–RHIC energies for the hard-EoS version of PHQMD in order to refine the conclusions drawn in Ref. [1].

We apply the chi-squared goodness-of-fit test, following the approach used in Ref. [2]. For each heavy-ion collision energy, we consider a set $O$ of $n$ physical observables, $O = \{O_1, \ldots, O_n\}$, measured at that energy and calculated within a given model. Each observable $O_i$ has a corresponding number

valeriy.kizka@karazin.ua
v.kizka@ispnpp.kiev.ua

of statistically independent data points $N_i$. For each collision energy, the total observed chi-squared value, the number of degrees of freedom $N$, and the $p$-value for the complete set $O$ are calculated as follows:

$$\chi^2_{obs,1-n} = \sum_{i=1}^{n} \chi^2_{obs,i}, N = \sum_{i=1}^{n} N_i, p = P(\chi^2_N \geq \chi^2_{obs,1-n}) \,, \qquad (1)$$

where $\chi^2_{obs,i}$ is calculated as described in Ref. [2], using Eq. (1) of that reference, and the $p$-value is computed using the ROOT 5.22 software framework developed at CERN [3]. Figure 1 shows the $p$-values for all three models as a function of energy in central heavy-ion collisions. In the absence of published covariance matrices, all experimental data points were treated as statistically independent.

When extracting experimental values from plots for the purpose of calculating the $\chi^2$ criterion, we took into account the fact that spectra presented as functions of transverse mass or transverse momentum are often plotted on logarithmic scales spanning several orders of magnitude. Such representations may create the impression of good agreement between theory and experiment, even in quantitative terms, while concealing appreciable relative deviations. Furthermore, the authors of the experimental publications themselves often point out that the statistical uncertainties are much smaller than the size of the plotting symbols and are therefore not visually distinguishable. In contrast, systematic uncertainties are typically of the order of 5–10% of the measured values and thus represent the dominant contribution to the total experimental uncertainty. Theoretical papers often do not discuss these issues and may simply reproduce the experimental plots, including the original symbol sizes. A rigorous statistical analysis therefore requires consulting the primary experimental sources cited by the authors of the theoretical studies. Consequently, rather than relying on the plots reproduced in Ref. [1], we extracted the experimental data directly from the original experimental publications. Moreover, when several theoretical curves are plotted together with experimental data, they may overlap with one another, making it difficult or even impossible to distinguish the individual curves and accurately read off their values. They may also completely obscure some experimental points, preventing their accurate extraction. On plots with logarithmic vertical axes spanning several orders of magnitude, the finite thickness of a theoretical curve can also make it difficult to determine its central value accurately. Although the conventional approach is to use the central line of a theoretical curve in such calculations, the aforementioned peculiarities in the graphical presentation of experimental and theoretical results mean that the resulting statistical criteria may ultimately depend, to some extent, on the visual acuity and manual precision of the researcher performing the analysis.

We found that Ref. [91] of Ref. [1] contains an incorrect arXiv identifier: nucl-ex/99040110 instead of the correct one, nucl-ex/9904010.

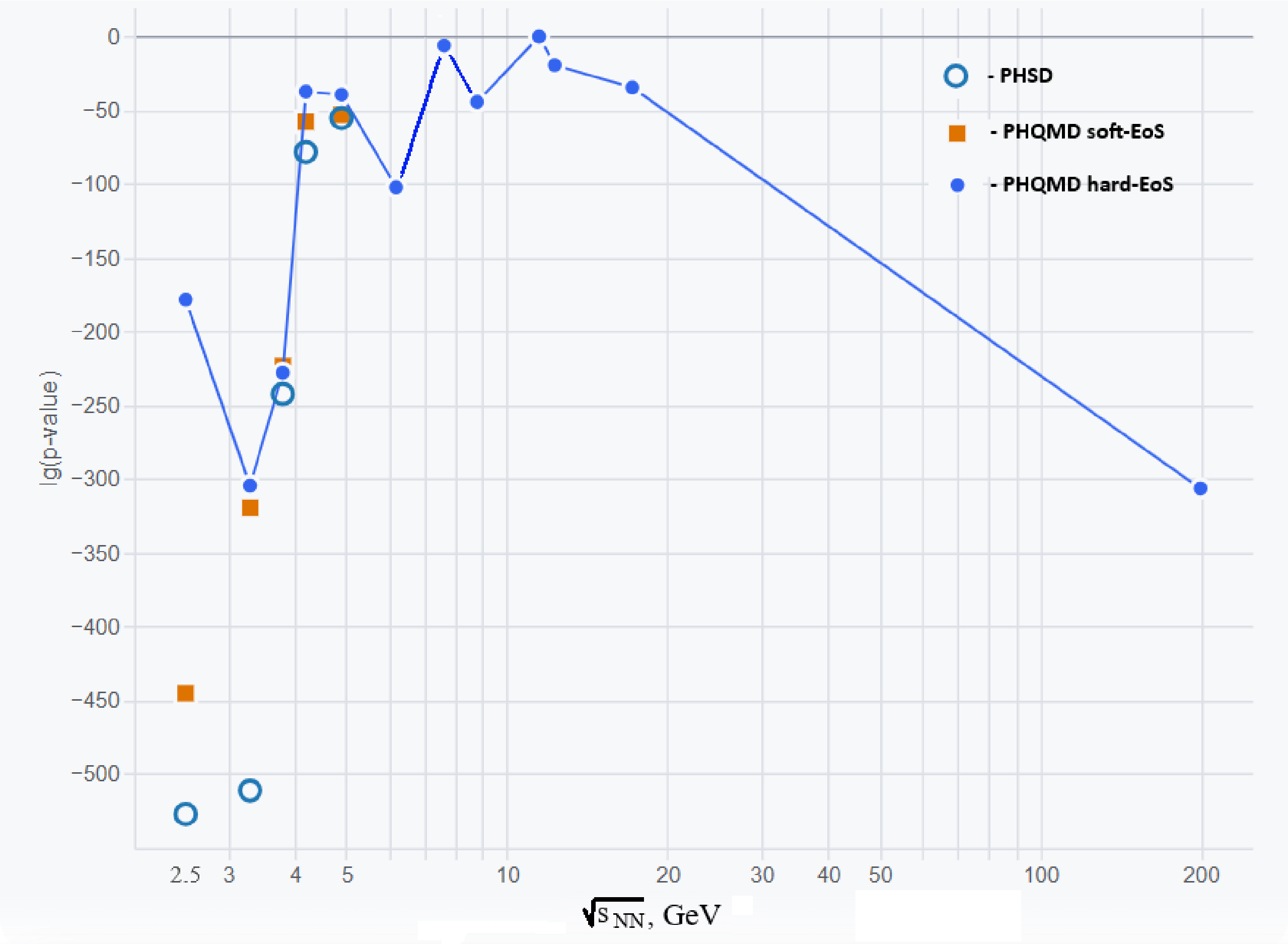

**Figure 1.** *p*-values as functions of $\sqrt{s_{NN}}$ for central heavy-ion collisions. The *p*-values were calculated using all data from Figs. 9-22(a) of Ref. [1]. The points corresponding to the hard-EoS version of PHQMD are connected by lines.

As shown in Fig. 1, all three model variants exhibit statistically significant discrepancies with the experimental data over nearly the entire energy range. However, a phenomenological theory describing complex phenomena is generally considered successful if it reproduces the characteristic scales of experimental observables and qualitatively captures their trends as functions of the relevant physical variables. From this perspective, all three model variants presented in Ref. [1] can be considered successful. The statistical test we applied indicates that the PHQMD version employing a hard EoS provides a better quantitative description of the entire dataset, at least at AGS energies, where all three model variants were compared. Only at $\sqrt{s_{NN}} = 3.8$ GeV in central Au+Au collisions does the version employing a soft EoS exhibit better statistical agreement with the experimental data ($p = 5.82 \cdot 10^{-224}$ for the soft and $p = 1.26 \cdot 10^{-228}$ for the hard EoS). Despite their very low p-values, the soft and hard EoS versions should not be regarded as physically inadequate, since both remain qualitatively sound models in the sense discussed above. At $\sqrt{s_{NN}} = 3.8$ GeV and above, all three calculations yield p-values of similar orders of magnitudes, while a rapid increase in the p-values is observed between $\sqrt{s_{NN}} = 3.3$ and 4.3 GeV. All three p-values reach a plateau at $\sqrt{s_{NN}} = 4.3$ GeV, with similar orders of magnitudes. In particular, these features raise the question of whether the trajectory of the central fireball region in the thermodynamic phase diagram, during its evolution from formation to freeze-out, could cross the boundary between hadronic and partially deconfined matter at $\sqrt{s_{NN}} = 3.3$ GeV, briefly enter the partonic phase at $\sqrt{s_{NN}} = 3.8$ GeV, and subsequently return to the partially deconfined domain at higher collision energies. This interpretation is put forward as a hypothesis, not as a conclusion drawn directly from the statistical test. It serves to illustrate how combining qualitative physical considerations with quantitative statistical analysis can provide a more comprehensive assessment of phenomenological models and help identify potentially significant or unusual physical regimes that might otherwise be overlooked.

At present, a substantial number of competing phenomenological models of heavy-ion collisions can be considered qualitatively successful, as they reproduce most experimental data points to within approximately one order of magnitude and capture the main trends in the dependence of observables on relevant physical variables. Given the complexity of the processes under study, achieving statistically satisfactory agreement between theoretical calculations and the entire body of available experimental data remains a major challenge. In this situation, we suggest a two-step approach to the interpretation of experimental results. First, one should identify models that provide a qualitatively adequate description of the empirical evidence, according to the criteria outlined above. Second, these models should be subjected to quantitative statistical tests in order to assess their agreement with experiment and identify those that perform better than their competitors. A $p$-value below 0.05 does not, by itself, provide grounds for discarding a phenomenological model, particularly when competing models exhibit similarly low $p$-values. Rather, if the models are tested against an identical set of observables using the same statistical procedure, their relative performance can provide useful guidance for subsequent physical analysis. This approach allows us to extract the maximum possible physical information from experimental data within the limitations of current theoretical methods. Conversely, describing all competing models as qualitatively successful without performing a quantitative statistical assessment provides little basis for distinguishing between their physical interpretations. It is also essential that competing models be compared using an identical set of physical observables. When this set encompasses the full available experimental dataset relevant to the phenomenon under investigation, such a comparison can be regarded as a global statistical assessment.

In summary, we refine the conclusions reached by the authors of Ref. [1] by showing that both versions of the PHQMD model provide a good qualitative description of the experimental data at SIS–AGS energies, reproducing most of the dataset at the order-of-magnitude level and capturing the characteristic trends in rapidity distributions and in $m_T$- and $p_T$-spectra. The hard-EoS version also provides a qualitatively adequate description of the data at SPS-RHIC energies. From a quantitative standpoint, the hard-EoS version of PHQMD provides better description of the experimental data at AGS energies than the soft-EoS version, with the exception of central Au + Au collisions at $\sqrt{s_{NN}}$ = 3.8 GeV, where the latter exhibits better statistical agreement. The rapid increase in the $p$-values for all three model calculations between $\sqrt{s_{NN}}$ = 3.3 and 4.3 GeV, followed by a plateau between $\sqrt{s_{NN}}$ = 4.3 and 4.8 GeV, may have a physical origin and warrants further investigation.

**AI-assisted tools:** OpenAI ChatGPT was used to assist with language editing and grammar checking. Google Gemini was used to generate a graphical representation of numerical data supplied by the author. The author independently verified graphical representation and reviewed the text.